\documentclass[preprint,12pt]{elsarticle}

\usepackage{amssymb}
\usepackage{amsmath}
\usepackage{graphicx}
\usepackage{float}
\usepackage{cuted}
\usepackage{capt-of}
\graphicspath{{figures/2/}{figures/3/}{figures/4/}{figures/5/}{figures/}{./}}
\usepackage{booktabs}
\usepackage{array}
\usepackage{xcolor}
\usepackage{url}
\usepackage{textcomp}

\newcommand{\todo}[1]{\textcolor{red}{[TODO: #1]}}

\newcommand{\bE}{\mathbf{E}}
\newcommand{\bH}{\mathbf{H}}
\newcommand{\bB}{\mathbf{B}}
\newcommand{\bD}{\mathbf{D}}
\newcommand{\bJ}{\mathbf{J}}

\newcommand{\br}{\mathbf{r}}

\newcommand{\eps}{\boldsymbol{\varepsilon}}
\newcommand{\unit}{\mathbf{I}}

\makeatletter
\newcommand{\correspondingmark}[1]{\def\@corref{\ensuremath{#1}\hskip-1pt}}
\makeatother

\journal{Computer Physics Communications}

\begin{document}

\begin{frontmatter}

  \title{PKURF-Cylinder: a
    3D FDFD full-wave solver for ICRF
    wave propagation and absorption in linear plasma devices}

  \author[1]{Changkun Shao\fnref{equalcontrib}}
  \author[1,2]{Ziyu Wang\fnref{equalcontrib}\correspondingmark{\ast}}
  \author[3]{Hiro Bhattarai}
  \author[1]{Junzhe Liu}
  \author[1]{Ziheng Zhou}
  \author[1]{Chang Liu}
  \author[1]{Tieshuan Fan}
  \author[2]{Baonian Wan\correspondingmark{\dagger}}
  \fntext[equalcontrib]{Changkun Shao and Ziyu Wang contributed equally to this work.}
  \nonumnote{\hspace*{-1.8em}$\ast$ Corresponding author.\\
    $\dagger$ Corresponding author.\\
    \textit{Email addresses:}\\
    \makebox[1.2em][l]{$\ast$}:\ ziyuwangpku2002@gmail.com (Ziyu Wang),\\
    \makebox[1.2em][l]{$\dagger$}:\ bnwan@ipp.ac.cn (Baonian Wan)}
  \affiliation[1]{organization={State Key Laboratory of Nuclear Physics and
    Technology, School of Physics, Peking University},
    city={Beijing}, postcode={100871}, country={China}}
  \affiliation[2]{organization={Institute of Plasma Physics, Chinese Academy
    of Sciences}, city={Hefei}, postcode={230031}, country={China}}
  \affiliation[3]{organization={Plasma Research Center, University of
    Tsukuba}, city={Tsukuba}, postcode={305-8577}, country={Japan}}

  \begin{abstract}
    We present PKURF-Cylinder (Plasma Kinetics Upon Radio Frequency), a
    three-dimensional finite-difference frequency-domain solver for ion cyclotron
    range of frequencies waves in a finite cylinder with conducting walls and end
    plates. The vector Helmholtz equation is discretized on a Cartesian Yee grid
    with edge-based unknowns, and the plasma enters as a local collisional cold
    dielectric tensor aligned with the field. No azimuthal mode expansion is used,
    so the antenna spectrum, wall reflection and cavity response follow from one
    solution, and a different antenna reuses the same grid. For a uniform column
    the computed radial wavenumber reproduces the analytical dispersion relation
    with second-order convergence. Single-loop, Nagoya and helical antennas are
    compared with TASK/WF3D in a GAMMA 10/PDX configuration, and the two codes
    agree in absorption, fields and total power. The code complements
    finite-element solvers and provides a base for finite-difference/finite-element
    coupling.
  \end{abstract}

  \begin{keyword}
    ICRF wave propagation \sep
    FDFD method
  \end{keyword}

\end{frontmatter}

\section{Introduction}
\label{sec:intro}

Auxiliary heating of fusion plasmas uses waves launched from antennas at the
plasma edge. At ion cyclotron frequencies the wave crosses the edge plasma,
deposits power where the frequency matches the local cyclotron frequency, and is
reflected by the walls, so the antenna, the density profile and the boundary
conditions determine the field together and a boundary-value problem has to be
solved \cite{Stix1992}. Linear devices use the same frequency band and similar
antennas, and their plasma column can be probed at many points along and across
its diameter, so a calculated field can be compared with a measured map rather
than with a global power balance \cite{Gekelman1991,Guittienne2021}.

Several linear devices share this layout but use the rf power differently. In
Pilot-PSI and Magnum-PSI, PSI-2, and NAGDIS-II the plasma is held against a
target to study erosion and detachment
\cite{vanRooij2009,Ohno2017,Linsmeier2017b}. Proto-MPEX combines a helicon
source with auxiliary heating \cite{Rapp2017,Piotrowicz2018}, and in
GAMMA 10/PDX the end loss of the ICRF-heated plasma serves as a divertor
simulator \cite{Nakashima2017}.

In the cylinder considered here the field is not a single travelling wave. The
azimuthal current pattern of the antenna fixes the launched spectrum, and a
loop, a Nagoya type-III and a helical winding differ in both azimuthal harmonic
content and axial phase \cite{Guittienne2021}. The sidewall and the end plates
reflect the field, and the modes that survive depend on the radius and the
length of the cavity \cite{Yamaguchi2006}. Reflectometry has measured the
internal propagation of ICRF waves in GAMMA 10 \cite{Ikezoe2017JINST}, probe
scans have measured the helicon field and its change under an axial mirror
array \cite{Vincena2001,Zhang2008}, and the radiation pattern of a large
helicon antenna in a dense hydrogen column agrees with a cold-plasma full-wave
calculation \cite{Caneses2017}. The density varies along the column and the end
regions let power leave. Close to a resonance the perpendicular wavelength
becomes shorter than the scale on which the equilibrium varies
\cite{Stix1992}.

In a uniform plasma the field follows from a cold dielectric tensor and the
resulting dispersion relation, whose roots give the fast, slow,
whistler-helicon and hybrid branches \cite{Stix1992}. For a uniform cylinder
the same roots give radial Bessel solutions, and the conducting wall selects a
discrete set of eigenvalues labelled by azimuthal and axial mode numbers; the
$m=1$ fast Alfv\'en eigenmodes of the GAMMA 10 central cell were identified in
this way \cite{Yamaguchi2006}. This gives the mode label and the perpendicular
wavenumber but not the field itself, because the density is not uniform and the
antenna is not a single harmonic. When the wavelength is short compared with
the equilibrium scale, ray tracing is used instead: a local dispersion relation
gives the wavevector and the attenuation along the ray \cite{Peysson2012}, with
the local roots supplied by a dispersion solver \cite{Xie2013pdre}, and BORAY
extends the method to axisymmetric plasmas with open field lines
\cite{Xie2022boray}. At 750~kHz a ray calculation for the KMAX mirror
reproduces the absorption level reported in the experiment, but gives no field
distribution inside the cavity \cite{Xie2022boray}.

Full-wave codes remove the short-wavelength assumption by solving the wave
equation on a grid: in one dimension the ion-ion hybrid layer and the
fast-wave conversion can be followed \cite{FuchsBers1988}. Two-dimensional
codes solve a poloidal cross section for one toroidal mode at a time: TORIC
includes finite-Larmor-radius corrections \cite{Brambilla1999}, AORSA keeps all
orders of the kinetic response \cite{Jaeger2001}, and both belong to the set of
codes compared on a common ITER case \cite{Budny2012}. In a cylinder the same
reduction expands the field in azimuthal harmonics, which is exact only if the
dielectric, the wall and the antenna are invariant in the azimuthal angle; a
broad antenna spectrum or a non-circular boundary couples the harmonics. The
same restriction applies to a straight column.

Three-dimensional codes are also in use. TASK/WF3D solves the frequency-domain
equation with finite elements and has been applied to the phase-controlled
antennas and to the slow-wave excitation in the GAMMA 10 central cell
\cite{Fukuyama2004,Yokoyama2015,Ikezoe2019}. Petra-M meshes the antenna and the
scrape-off layer together with the plasma in a full-torus NSTX-U calculation
\cite{Shiraiwa2017,Bertelli2022,Shiraiwa2023}, and RAPLICASOL uses a commercial
finite-element environment for the slow-wave and lower-hybrid response of an
ion source \cite{Usoltceva2019}.

We take a different route, and it is the contribution of this paper.
PKURF-Cylinder writes the vector Helmholtz equation on a Cartesian Yee grid
inside a finite conducting cylinder, with a collisional cold-plasma tensor and
a prescribed antenna current
\cite{Stix1992,Yee1966}. No azimuthal expansion is used, so one solution
contains the antenna spectrum, the wall reflection and the cavity response, and
because the stencil is local and fixed a different antenna current is evaluated
on the same grid without a new mesh, and a loop, a Nagoya type-III and a helical
winding share one discretization. The code is verified against the analytical
dispersion relation of a uniform column, where grid refinement gives
second-order convergence, and compared with TASK/WF3D for the three antennas,
with agreement in the absorption regions, the field distributions and the total
absorbed power. The paper is organized as follows. Section~\ref{sec:model}
describes the physical model, Section~\ref{sec:numerics} the numerical method,
Section~\ref{sec:dispersion} the verification against the analytical dispersion
relation, Section~\ref{sec:benchmark} the benchmark with \mbox{TASK/WF3D}, and
Section~\ref{sec:summary} the summary and outlook.

\section{Physical model}
\label{sec:model}

\subsection{Geometry and assumptions}

The computational domain is a finite straight cylinder of radius $R_c$ and
axial length $L$, whose sidewall ($r=R_c$) and both endcaps are perfect
conductors. A plasma column of radius $R_p<R_c$ occupies the central
region, coaxial with the cavity; the annular gap between $R_p$ and $R_c$ is
vacuum. A current-carrying antenna of radius $R_a$ ($R_p<R_a<R_c$) is
placed in the vacuum region at axial position $z_a$.

All field quantities are phasors with the $\exp(-i\omega t)$ convention,
and the analysis uses SI units. The model is deliberately limited to the
cold, linear, local regime: the plasma is described by a collisional
cold-plasma dielectric tensor, the antenna is a prescribed current
distribution whose shape and support are set by the input function, and the
plasma does not react on the antenna impedance.

\subsection{Frequency-domain Maxwell equations and governing equation}

With the $\exp(-i\omega t)$ convention, Faraday's law and Amp\`ere's law
read
\begin{equation}
  \nabla\times\bE = i\omega\bB,\qquad
  \nabla\times\bB = \mu_0\left(\bJ_{\mathrm{ant}} + \bJ_p
  - i\omega\varepsilon_0\bE\right) .
  \label{eq:maxwell}
\end{equation}
The whole plasma response to the electromagnetic field sits in the response
current $\bJ_p$, which follows from linearizing the cold-plasma momentum
equation of the next subsection. Its solution can be written in equivalent
dielectric form
\begin{equation}
  \bJ_p = -i\omega\varepsilon_0(\eps_r-\unit)\bE ,
  \label{eq:response}
\end{equation}
where $\eps_r$ is the effective relative dielectric tensor ($\eps_r=\unit$
in vacuum). Substituting Eq.~\eqref{eq:response} into Amp\`ere's law and
eliminating the magnetic field gives the vector Helmholtz equation solved
here,
\begin{equation}
  \nabla\times\nabla\times\bE - k_0^{2}\,\eps_r\,\bE
  = i\omega\mu_0\,\bJ_{\mathrm{ant}},
  \qquad k_0=\frac{\omega}{c_0}.
  \label{eq:helmholtz}
\end{equation}
The time-averaged power density absorbed by the plasma and that injected by
the antenna are
\begin{equation}
  p_{\mathrm{abs}} = \tfrac12\,\mathrm{Re}\!\left(\bJ_p\cdot\bE^{*}\right),
  \qquad
  p_{\mathrm{ant}} = -\tfrac12\,\mathrm{Re}\!\left(\bJ_{\mathrm{ant}}\cdot\bE^{*}\right).
  \label{eq:power}
\end{equation}

\subsection{Linearization of the plasma response and dielectric tensor}

The tensor $\eps_r$ in Eq.~\eqref{eq:helmholtz} comes from linearizing the
fluid equations of the cold-plasma model. Write the velocity of each species
as a zero equilibrium value plus a first-order radio-frequency perturbation,
and drop quadratic terms in the perturbation. The single-particle momentum
equation then becomes, in the $\exp(-i\omega t)$ convention,
\begin{equation}
  m_s a_s \mathbf v_s = q_s\left(\bE + \mathbf v_s\times\bB_0\right),
  \qquad a_s=\nu_s-i\omega ,
  \label{eq:momentum}
\end{equation}
where $\bB_0$ is the prescribed static magnetic field and $\nu_s$ the
collision frequency. Eq.~\eqref{eq:momentum} is linear in $\bE$: solving for
$\mathbf v_s$ and summing over all species gives the response current
$\bJ_p=\sum_s n_sq_s\mathbf v_s$, and writing it in the equivalent
dielectric form of Eq.~\eqref{eq:response} yields the components of
$\eps_r$. Stix gives the classical cold-plasma tensor \cite{Stix1992}. In a
local orthogonal basis along $\bB_0$ it reads
\begin{equation}
  \eps_b =
  \begin{pmatrix}
    S  & C & 0 \\
    -C & S & 0 \\
    0  & 0 & P
  \end{pmatrix},
\end{equation}
with the cyclotron frequency $\Omega_s=q_s|\bB_0|/m_s$ and the squared
plasma frequency $\omega_{p,s}^{2}=n_sq_s^{2}/(\varepsilon_0 m_s)$. The sum
runs over electrons and all ion species,
\begin{equation}
  \begin{aligned}
    S & = 1+\sum_s \frac{i\,\omega_{p,s}^{2}a_s}{\omega\,(a_s^{2}+\Omega_s^{2})},    \\
    C & = \sum_s \frac{i\,\omega_{p,s}^{2}\Omega_s}{\omega\,(a_s^{2}+\Omega_s^{2})}, \\
    P & = 1+\sum_s \frac{i\,\omega_{p,s}^{2}}{\omega\,a_s}.
  \end{aligned}
  \label{eq:stix}
\end{equation}

\subsection{Boundary conditions}

By default the cylindrical sidewall and both endcaps are perfect electric
conductors (PEC) and satisfy
$\mathbf n\times\bE=0$; the normal electric field is not constrained by this
condition. On the Yee grid, the wall-edge unknowns that carry tangential
electric field components are removed from the unknown set, while the
normal-edge unknowns are kept. For dispersion calculations, $z=0$ and $z=L$
can be made periodic, so that the corresponding edge unknowns at the two
ends are joined. The axial wavenumber is then $k_z=2\pi n/L$, not the
standing-wave eigenvalue selected by PEC endcaps.

To approximate an open boundary, the code adds a scalar artificial
conductivity $\sigma>0$ only in a chosen region and writes it into the
imaginary part of the dielectric tensor,
\begin{equation}
  \boldsymbol\varepsilon_{\mathrm{eff}}
  =\boldsymbol\varepsilon+i\frac{\sigma}{\omega\varepsilon_0}\unit .
  \label{eq:absorbing-epsilon}
\end{equation}
Amp\`ere's law in the frequency domain shows directly why this correction
represents absorption. With our $\exp(-i\omega t)$
convention, the displacement-current term is
$-i\omega\varepsilon_0\boldsymbol\varepsilon\bE$. Substituting
Eq.~\eqref{eq:absorbing-epsilon} adds the term
$-i\omega\varepsilon_0\bigl(i\sigma/(\omega\varepsilon_0)\unit\bE\bigr)
=\sigma\bE$, which is exactly the Ohmic current
$\bJ_\sigma=\sigma\bE$. A positive $\sigma$ therefore does not merely change
the wave speed; it adds a dissipative current in phase with the field.
Averaged over a period, this current absorbs from the electromagnetic field
the power density
\begin{equation}
  p_\sigma=\frac12\operatorname{Re}
  \left(\bE^*\!\cdot\bJ_\sigma\right)
  =\frac12\sigma\,\bE^*\!\cdot\bE
  =\frac12\sigma|\bE|^2>0 .
  \label{eq:absorber-power}
\end{equation}
Energy that enters this region is thus converted continuously into Joule
heat, and the power falls along the propagation direction. Take a plane
wave in a uniform isotropic medium with propagation constant
$k=k_r+ik_i$; the spatial factor is $e^{ikx}=e^{ik_rx}e^{-k_ix}$. The
passive decaying branch has $k_i>0$, so the field amplitude decays as
$e^{-k_ix}$ and the power as $e^{-2k_ix}$. In a plasma the wavenumber and
polarization follow from the anisotropic tensor, so this scalar plane-wave
formula need not apply; the positive dissipation of
Eq.~\eqref{eq:absorber-power} still holds. The sign of
$+i\sigma/(\omega\varepsilon_0)$ depends on our $\exp(-i\omega t)$
convention. With the opposite convention the sign of the imaginary part
must also be reversed.

The code adds this term to the cold-plasma dielectric tensor as an
isotropic diagonal correction, so all three electric field components are
dissipated; raising the plasma collision frequency instead acts through the
anisotropic tensor and may not damp the perpendicular components
effectively. This volume absorber is a frequency-domain sponge layer, not a
perfectly matched layer (PML). It does not remove reflections. It makes the
outgoing wave decay before it reaches the retained outer PEC wall, which
reduces the amplitude reflected back into the computational domain.

\subsection{Input settings}

The input fields are the static magnetic field $\bB_0(\br)$, the electron
density $n_e(\br)$, and the antenna current density
$\bJ_{\mathrm{ant}}(\br)$. All three are given in the same way: the user
defines them with custom functions (scripts), which the code evaluates
point by point before the solve. They are prescribed fields, not unknowns,
and their spatial form is completely free.

Only the electron density is given. Ion densities are not input separately:
they follow from quasineutrality and the prescribed charge fractions, and
each ion species carries its own collision rate.

The remaining inputs are scalar constants collected in a configuration
file. They include the dimensions of the cavity and the plasma column
($R_c$, $L$, and $R_p$), the radio-frequency angular frequency $\omega$,
the ion species with their charges, masses, and charge fractions, the
collision rate $\nu/\omega$, and the settings for the boundary conditions
and the artificial absorber.

\subsection{Linear boundary-value problem}

Given the angular frequency $\omega$, the antenna current density
$\bJ_{\mathrm{ant}}(\br)$, the static magnetic field $\bB_0(\br)$, and the
density profiles of all species, the task is to find the complex vector
field $\bE$ that satisfies the boundary conditions.
Eq.~\eqref{eq:helmholtz} is linear in $\bE$ and its source is a given
current density, so the problem is a linear boundary-value problem, whose
discretization gives a sparse complex linear system
\begin{equation}
  A\,\mathbf x = \mathbf b ,
  \label{eq:linsys}
\end{equation}
where $\mathbf x$ holds the electric field unknowns, $A=A(\omega)$ is the
discrete curl--curl operator including the dielectric tensor, and
$\mathbf b$ follows from the antenna current. Section~\ref{sec:numerics}
gives the details of the discretization and assembly. The system is solved
directly on the three-dimensional grid with PETSc and MUMPS
\cite{PETSc,MUMPS}, without an azimuthal mode expansion.

\section{Numerical method}
\label{sec:numerics}

This section discretizes Eq.~\eqref{eq:helmholtz} into the linear system of
Eq.~\eqref{eq:linsys}. Both the electric field unknowns and the scalar
equations sit on the oriented edges of the Yee grid: each edge carries one
complex unknown and one equation. We use an $x$-directed edge to show how
the curl--curl and dielectric terms are assembled; the other directions
follow by permuting the axes. On each edge the source term takes the
corresponding component of the antenna current density. The assembled
discrete dielectric matrix is also used to compute the discrete absorbed
power.

\subsection{Grid and unknowns}
\label{sec:numerics-grid}

\begin{figure}[!htb]
  \centering
  \includegraphics[width=0.45\linewidth]{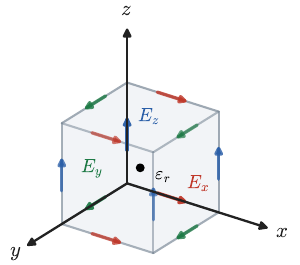}
  \caption{One cubic cell. Each edge carries one unknown at its midpoint.
    Colors distinguish $E_x$, $E_y$, and $E_z$, and the arrows give the
    positive direction of each unknown.}
  \label{fig:yee-cell}
\end{figure}

The computational domain is $[-R_c,R_c]^2\times[0,L]$, divided by a uniform
Cartesian grid into an array of cubes with spacings
$\Delta x=\Delta y=2R_c/(n_x-1)$ and $\Delta z=L/(n_z-1)$; each cube is a
cell. The electric field is the only discrete unknown: one complex
value at the midpoint of every edge, pointing along it, so that $E_x$,
$E_y$, and $E_z$ are sampled in a staggered way \cite{Yee1966}. Equations
and unknowns correspond one to one. Projecting the vector equation on each
edge onto the edge direction gives a scalar equation, with the $x$ edge
taking the $x$ component and the $y$ and $z$ edges likewise, evaluated
at the midpoint of that edge. Figure~\ref{fig:yee-cell} shows the
placement inside one cell.

\begin{figure}[!htb]
  \centering
  \includegraphics[width=0.52\linewidth]{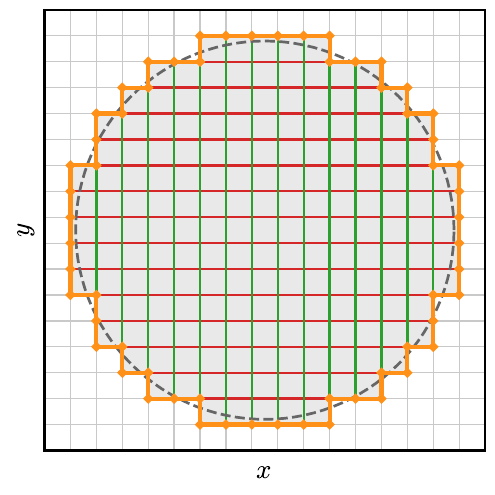}
  \caption{The simulated boundary in the $x$--$y$ cross section. Gray
    cells are active cells with centers at $r<R_c$, the dashed line is the
    cavity wall, and the short segments are edge unknowns colored as in
    Fig.~\ref{fig:yee-cell}. PEC is imposed on the orange edges. This is a
    schematic; the actual grid is much finer.}
  \label{fig:staircase}
\end{figure}

\begin{figure}[!htb]
  \centering
  \includegraphics[width=0.55\linewidth]{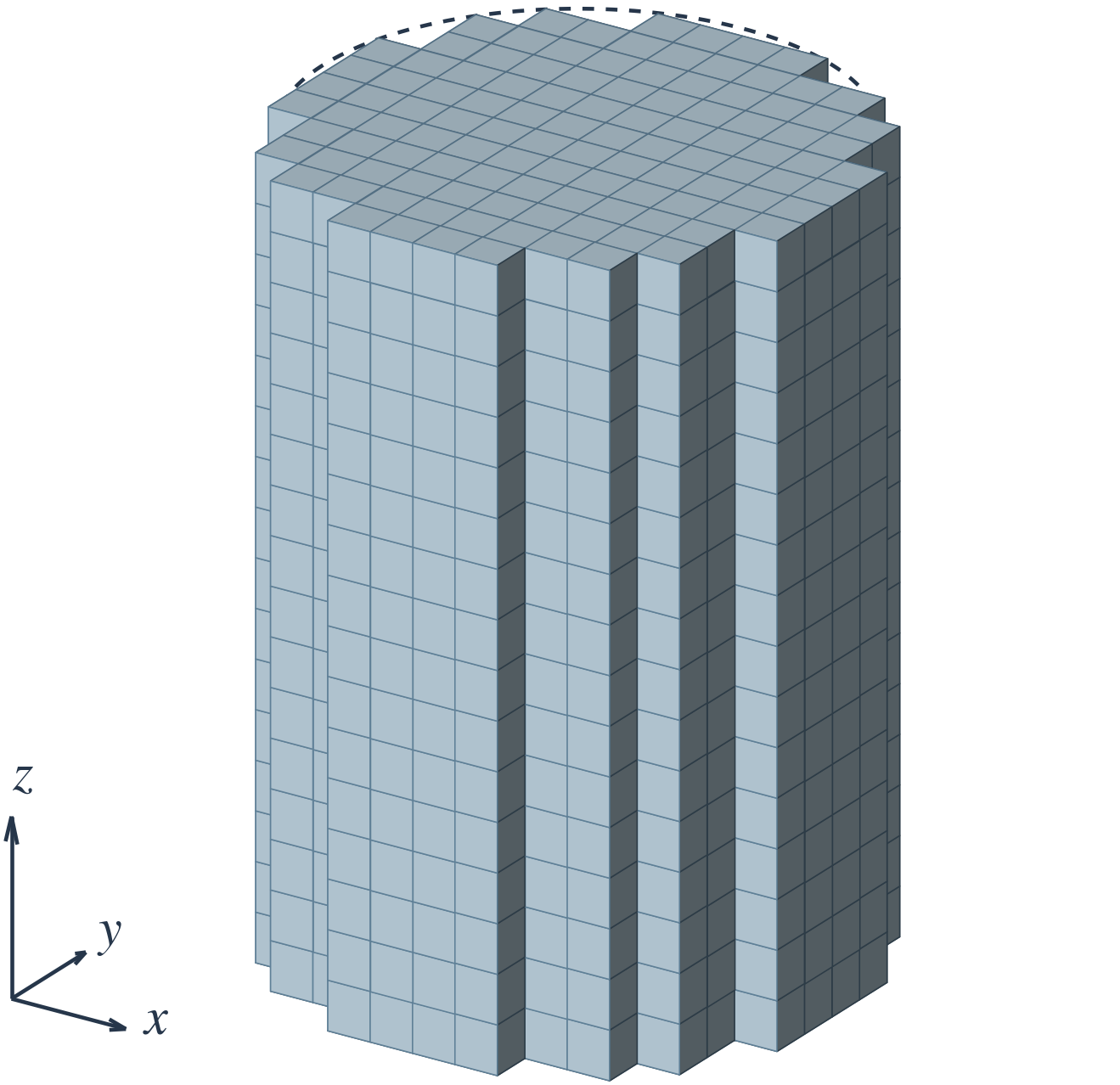}
  \caption{Three-dimensional Cartesian discretization of the cylindrical
    cavity. The active cells form the stepped sidewall, and the dashed
    circle marks the nominal circular wall on the upper endcap. The grid
    shown is much coarser than in the simulations.}
  \label{fig:cylinder-grid}
\end{figure}

Not all cells take part in the calculation. Cells whose centers satisfy
$r<R_c$ are active cells; cells outside them do not enter the system,
so the cavity wall appears as a staircase in the $x$--$y$ cross section
(Fig.~\ref{fig:staircase}). The same rule applies in three dimensions: the
active cells form a stepped cylinder between the two endcaps, and because
$\Delta z$ is uniform the cross section repeats unchanged along the axis
(Fig.~\ref{fig:cylinder-grid}).

\begin{figure*}[t]
  \centering
  \begin{minipage}[b]{0.31\textwidth}
    \centering
    \includegraphics[width=\linewidth]{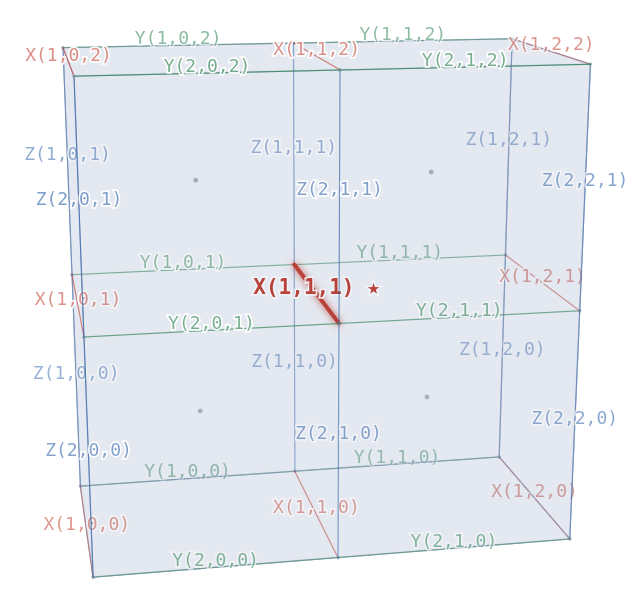}\\[2pt]
    (a)
  \end{minipage}\hfill
  \begin{minipage}[b]{0.31\textwidth}
    \centering
    \includegraphics[width=\linewidth]{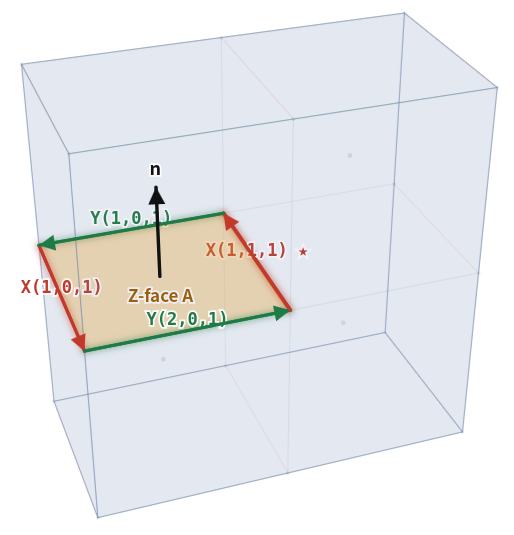}\\[2pt]
    (b)
  \end{minipage}\hfill
  \begin{minipage}[b]{0.31\textwidth}
    \centering
    \includegraphics[width=\linewidth]{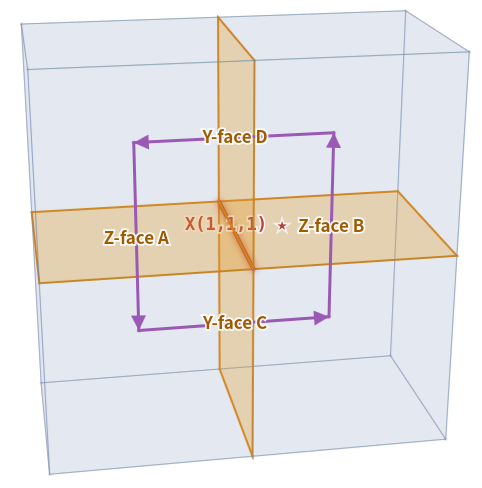}\\[2pt]
    (c)
  \end{minipage}
  \caption{Assembly of the $\nabla\times\nabla\times\bE$ term. (a) The
    $1\times2\times2$ cell neighborhood around the target edge $X(1,1,1)$
    (thick red). Red, green, and blue mark $x$-, $y$-, and $z$-directed
    edges, each labeled $X/Y/Z(i,j,k)$. The examples here and in
    Section~\ref{sec:numerics-material} use the equation row of
    $X(1,1,1)$. (b) For $\nabla\times\bE$, the circulation around face A
    divided by the face area; the four edges of face A enter with the signs
    of the traversal (Eq.~\eqref{eq:face-curl}). (c) For
    $\nabla\times\nabla\times\bE$, the target edge is shared by faces A and
    B (normal $z$, $y-$ and $y+$ sides) and C and D (normal $y$, $z-$ and
    $z+$ sides); the rectangular loop (purple) passes through the four face
    centers around the target edge, and its circulation is divided by the
    loop area (Eq.~\eqref{eq:edge-second-curl}).}
  \label{fig:curl-panels}
\end{figure*}

\subsection{Curl--curl term}
\label{sec:numerics-curl}

We take the $x$-directed edge $X(1,1,1)$ as an example, shown in
Fig.~\ref{fig:curl-panels}(a). Let $E_x(i,j,k)$, $E_y(i,j,k)$, and
$E_z(i,j,k)$ be the unknowns on edges $X(i,j,k)$, $Y(i,j,k)$, and
$Z(i,j,k)$. This subsection shows how this edge and its neighbors are
assembled into the curl--curl term.

We first compute the discrete $\nabla\times\bE$ on face A, highlighted in
Fig.~\ref{fig:curl-panels}(b). Going once
around face A (right-hand rule, normal $+z$), multiply the values on its
four edges $X(1,0,1)$, $X(1,1,1)$, $Y(1,0,1)$, and $Y(2,0,1)$ by the edge
lengths, sum them with the signs of the traversal, and divide by the face
area $\Delta x\,\Delta y$:
\begin{equation}
  \begin{aligned}
    F_z(A)&=\frac{1}{\Delta x\,\Delta y}
             \oint_{\partial A}\bE\cdot\mathrm d\mathbf l\\
          &=\frac{E_y(2,0,1)-E_y(1,0,1)}{\Delta x}\\
          &\quad-\frac{E_x(1,1,1)-E_x(1,0,1)}{\Delta y}.
  \end{aligned}
  \label{eq:face-curl}
\end{equation}
This is the discrete value of $(\nabla\times\bE)_z$ on face A, located at
the face center; the subscript of $F$ is the face normal. The target edge
$X(1,1,1)$ is one of the four edges of face A.

The second curl $\nabla\times\nabla\times\bE$ is built in the same way. In
Fig.~\ref{fig:curl-panels}(c), the target edge is common to the four faces
A, B, C, and D. Their center values are $F_z$ (A, B) and $F_y$
(C, D). Take the purple rectangular loop $\gamma_e$ through the four face
centers, with sides $\Delta y$ and $\Delta z$ and area
$\Delta y\,\Delta z$. Along $\gamma_e$, multiply the face value on each
side by the side length, sum with the signs of the traversal, and divide by
the loop area:
\begin{equation}
  \begin{aligned}
    (\nabla\times\nabla\times\bE)_x\big|_{e}
      &=\frac{1}{\Delta y\,\Delta z}
         \oint_{\gamma_e}(\nabla\times\bE)\cdot\mathrm d\mathbf l\\
      &=\frac{F_z(B)-F_z(A)}{\Delta y}
        -\frac{F_y(D)-F_y(C)}{\Delta z}.
  \end{aligned}
  \label{eq:edge-second-curl}
\end{equation}
This is the discrete value of $(\nabla\times\nabla\times\bE)_x$ on the
target edge, located at the edge midpoint.

\begin{figure}[!htb]
  \centering
  \includegraphics[width=0.5\linewidth]{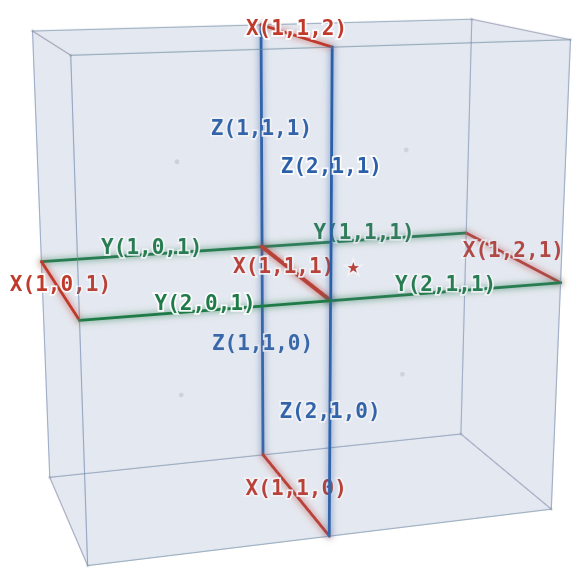}
  \caption{All 13 unknowns of the equation row for $X(1,1,1)$
    (highlighted): the edge itself, four neighboring $x$ edges, and eight
    $y$ and $z$ edges. Eq.~\eqref{eq:curlrow} gives their coefficients and
    signs.}
  \label{fig:curl-stencil}
\end{figure}

Substituting the four face values of Eq.~\eqref{eq:face-curl} into
Eq.~\eqref{eq:edge-second-curl} and collecting terms by unknown gives the
equation on edge $X(1,1,1)$, which involves 13 unknowns
(Fig.~\ref{fig:curl-stencil}):
\begin{equation}
  \medmuskip=2mu\relax
  \begin{aligned}
    &(\nabla\times\nabla\times\bE)_x\big|_{X(1,1,1)}\\
    ={}&\frac{2E_x(1,1,1)-E_x(1,0,1)-E_x(1,2,1)}{\Delta y^{2}}\\
       &+\frac{2E_x(1,1,1)-E_x(1,1,0)-E_x(1,1,2)}{\Delta z^{2}}\\
       &+\frac{E_y(2,1,1)-E_y(1,1,1)-E_y(2,0,1)+E_y(1,0,1)}
              {\Delta x\,\Delta y}\\
       &+\frac{E_z(2,1,1)-E_z(1,1,1)-E_z(2,1,0)+E_z(1,1,0)}
              {\Delta x\,\Delta z}.
  \end{aligned}
  \label{eq:curlrow}
\end{equation}
The equations for $y$- and $z$-directed edges follow by swapping the axes.
Writing such an equation for every edge in the active region assembles the
matrix $K$ row by row.

\subsection{Finite-difference discretization of the plasma dielectric tensor}
\label{sec:numerics-material}

The equation on the target edge needs the edge value of
$(\eps_r\bE)_x=\varepsilon_{xx}E_x+\varepsilon_{xy}E_y+\varepsilon_{xz}E_z$.
The Yee grid stores the components separately, so the target edge holds
$E_x$ but not $E_y$ or $E_z$, and $\eps_r$ lives at the cell center.
Because the three quantities sit in different places, the code gathers
neighboring edge values into each cell with weights, multiplies them by the
cell-centered $\eps_r$, and scatters the result back to the edges with
weights.

\begin{figure}[!htb]
  \centering
  \includegraphics[width=0.48\linewidth]{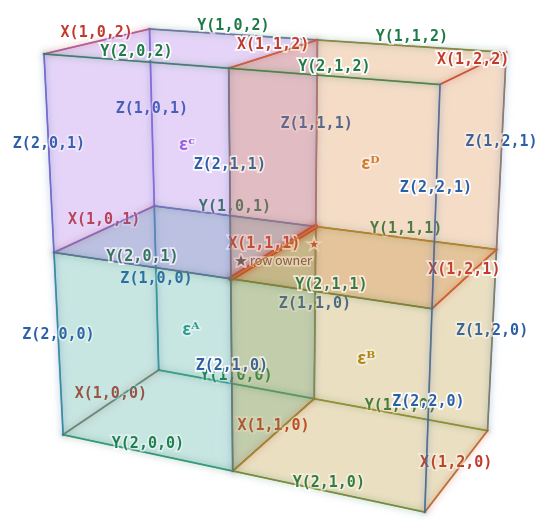}
  \caption{The four cells involved in the dielectric term. The target edge
    $X(1,1,1)$ (red) is shared by four cells in a transverse $2\times2$
    arrangement (colored $\eps^{\mathrm A}$--$\eps^{\mathrm D}$). Each cell
    contributes the dielectric tensor at its own center.}
  \label{fig:mat-cells}
\end{figure}

\begin{figure}[!htb]
  \centering
  \includegraphics[width=0.52\linewidth]{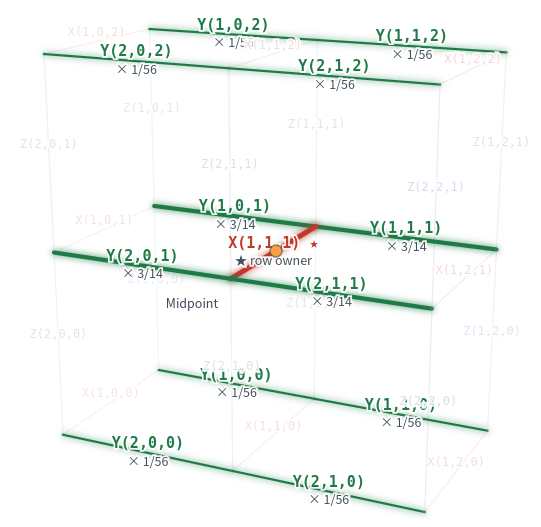}
  \caption{Contributions to the weighted average of $E_y$. Thicker green
    lines mean larger weights in $\eps_{xy}E_y$.}
  \label{fig:mat-v4}
\end{figure}

An edge is shared by four cells in a transverse $2\times2$ arrangement
(Fig.~\ref{fig:mat-cells}), and each cell contributes to the equation with
weight $1/4$ (Fig.~\ref{fig:mat-v4}). Each cell uses only the $\eps_r$ at
its own center.

\newpage
The value of $\varepsilon_{xx}E_x$ on the target edge is an average over the
four cells. In each cell, its four $x$ edges are averaged with weights
set by their transverse offsets from the target edge: $36/49$ for the edge
itself, $6/49$ for each of the two edges offset by one cell in $y$ or $z$,
and $1/49$ for the edge offset in both directions. The average is
multiplied by the cell-centered $\varepsilon_{xx}$. With the cells
$\eps^{\mathrm A}$--$\eps^{\mathrm D}$ of Fig.~\ref{fig:mat-cells} and their
edge indices,
\begin{equation}
  \begin{aligned}
    \varepsilon_{xx}E_x={}&\frac{1}{4}\big[
      \varepsilon^{\mathrm A}_{xx}\big(\tfrac{36}{49}E_x(1,1,1)+\tfrac{6}{49}E_x(1,0,1)\\
      &\quad+\tfrac{6}{49}E_x(1,1,0)+\tfrac{1}{49}E_x(1,0,0)\big)\\
      &+\varepsilon^{\mathrm B}_{xx}\big(\tfrac{36}{49}E_x(1,1,1)+\tfrac{6}{49}E_x(1,2,1)\\
      &\quad+\tfrac{6}{49}E_x(1,1,0)+\tfrac{1}{49}E_x(1,2,0)\big)\\
      &+\varepsilon^{\mathrm C}_{xx}\big(\tfrac{36}{49}E_x(1,1,1)+\tfrac{6}{49}E_x(1,0,1)\\
      &\quad+\tfrac{6}{49}E_x(1,1,2)+\tfrac{1}{49}E_x(1,0,2)\big)\\
      &+\varepsilon^{\mathrm D}_{xx}\big(\tfrac{36}{49}E_x(1,1,1)+\tfrac{6}{49}E_x(1,2,1)\\
      &\quad+\tfrac{6}{49}E_x(1,1,2)+\tfrac{1}{49}E_x(1,2,2)\big)\big].
  \end{aligned}
  \label{eq:mat-xx}
\end{equation}

The value of $\varepsilon_{xy}E_y$ is likewise averaged over the four cells. In each cell its four $y$ edges are averaged with weight $3/7$ for
the two edges that share an endpoint with the target edge and $1/14$ for
the other two. With the numbering of Fig.~\ref{fig:mat-cells},
\begin{equation}
  \begin{aligned}
    \varepsilon_{xy}E_y={}&\frac{1}{4}\big[
      \varepsilon^{\mathrm A}_{xy}\big(\tfrac{3}{7}E_y(1,0,1)+\tfrac{3}{7}E_y(2,0,1)\\
      &\quad+\tfrac{1}{14}E_y(1,0,0)+\tfrac{1}{14}E_y(2,0,0)\big)\\
      &+\varepsilon^{\mathrm B}_{xy}\big(\tfrac{3}{7}E_y(1,1,1)+\tfrac{3}{7}E_y(2,1,1)\\
      &\quad+\tfrac{1}{14}E_y(1,1,0)+\tfrac{1}{14}E_y(2,1,0)\big)\\
      &+\varepsilon^{\mathrm C}_{xy}\big(\tfrac{3}{7}E_y(1,0,1)+\tfrac{3}{7}E_y(2,0,1)\\
      &\quad+\tfrac{1}{14}E_y(1,0,2)+\tfrac{1}{14}E_y(2,0,2)\big)\\
      &+\varepsilon^{\mathrm D}_{xy}\big(\tfrac{3}{7}E_y(1,1,1)+\tfrac{3}{7}E_y(2,1,1)\\
      &\quad+\tfrac{1}{14}E_y(1,1,2)+\tfrac{1}{14}E_y(2,1,2)\big)\big].
  \end{aligned}
  \label{eq:mat-xy}
\end{equation}
Replacing $y$ with $z$ gives the expansion of $\varepsilon_{xz}E_z$.

Assembly accumulates these contributions edge by edge into the discrete
dielectric matrix $M$. The matrix is multiplied by $-k_0^2$ and enters
$A=K-k_0^2M$.

\section{Verification of the dispersion relation}
\label{sec:dispersion}

In the source-free region a uniform cold plasma cylinder has an analytical
solution, which we compare with the simulation to verify the correctness of
PKURF-Cylinder.

\subsection{Case setup}

A uniform cold plasma fills the cylindrical cavity. The cavity has radius
$R_c=0.363$\,m and axial length $L=0.6458$\,m, and its sidewall is a
perfect conductor. The magnetic field $\bB_0=(0,0,2.47)$\,T and the
electron density $n_e=1.0\times10^{20}$\,m$^{-3}$ are uniform. The ions are 95\% D$^+$ and 5\% H$^+$ by charge
density, and the normalized collision frequency is
$\nu/\omega=1\times10^{-4}$.

The axial boundary is periodic: edges in the $z=0$ and $z=L$ planes are
merged into one unknown, so the axial wavenumber is
$k_z=2\pi/L=9.7297$\,m$^{-1}$. Two artificial absorbing layers sit in the
radial direction. The outer layer runs from $r=0.3146$\,m to the cavity wall
and absorbs the outward-propagating fast wave; the inner layer at
$r<0.030$\,m absorbs the part that propagates toward the axis. The medium
between them stays uniform, where the analytical solution holds.

The antenna current sits on the cylindrical surface $r_0=0.06$\,m and is
directed along $\varphi$, with a magnitude independent of $\varphi$ and $z$
and a phase $\exp(ik_z z)$, which is a single axial harmonic. The source is
axisymmetric, so it drives only the $m=0$ mode.

The grid has $151\times151\times21$ nodes, with transverse spacings
$\Delta x=\Delta y=4.84$\,mm and axial spacing $\Delta z=32.29$\,mm.

\subsection{Analytical solution}

In the uniform source-free region, Eq.~\eqref{eq:helmholtz} reduces to
\begin{equation}
  \nabla\times\nabla\times\bE-k_0^2\,\eps_b\,\bE=0 .
  \label{eq:uniform-wave}
\end{equation}
The source and the boundaries are axisymmetric in cylindrical geometry, so
$\partial_\varphi=0$, and the periodic boundary and the source fix the
axial dependence to $e^{ik_z z}$. Let $E_r$, $E_\varphi$, and $E_z$ be the
three complex amplitudes. The components of the curl--curl operator are
\begin{equation}
  \begin{aligned}
    (\nabla\times\nabla\times\bE)_r&=k_z^2E_r+ik_zE_z',\\
    (\nabla\times\nabla\times\bE)_\varphi&=
    k_z^2E_\varphi-\left(E_\varphi''+\frac{E_\varphi'}{r}-\frac{E_\varphi}{r^2}\right),\\
    (\nabla\times\nabla\times\bE)_z&=
    ik_z\left(E_r'+\frac{E_r}{r}\right)
    -\left(E_z''+\frac{E_z'}{r}\right),
  \end{aligned}
  \label{eq:curl-components}
\end{equation}
with primes denoting $d/dr$. Substituting
Eq.~\eqref{eq:curl-components} and
$\eps_b\bE=(SE_r+CE_\varphi,\,-CE_r+SE_\varphi,\,PE_z)$ into
Eq.~\eqref{eq:uniform-wave} gives three coupled radial equations,
\begin{equation}
  \begin{aligned}
    k_z^2E_r+ik_zE_z'-k_0^2(SE_r+CE_\varphi)&=0,\\
    k_z^2E_\varphi-\left(E_\varphi''+\frac{E_\varphi'}{r}-\frac{E_\varphi}{r^2}\right)
    -k_0^2(-CE_r+SE_\varphi)&=0,\\
    ik_z\left(E_r'+\frac{E_r}{r}\right)
    -\left(E_z''+\frac{E_z'}{r}\right)-k_0^2PE_z&=0 .
  \end{aligned}
  \label{eq:radial-system}
\end{equation}
Take a solution of the form
\begin{equation}
  E_r=\alpha J_1(k_\perp r),\quad
  E_\varphi=\beta J_1(k_\perp r),\quad
  E_z=\gamma J_0(k_\perp r),
  \label{eq:bessel-ansatz}
\end{equation}
with radial wavenumber $k_\perp$ and constants $\alpha$, $\beta$, and
$\gamma$. The Bessel identities
\begin{equation}
  \begin{aligned}
    &\frac1r\frac{d}{dr}\left[rJ_1(k_\perp r)\right]=k_\perp J_0(k_\perp r),\\
    &J_1''+\frac{J_1'}{r}-\frac{J_1}{r^2}=-k_\perp^2J_1,\\
    &J_0''+\frac{J_0'}{r}=-k_\perp^2J_0 ,
  \end{aligned}
  \label{eq:bessel-identities}
\end{equation}
with primes here taken with respect to $k_\perp r$, remove all radial
derivatives from Eq.~\eqref{eq:radial-system} and leave an algebraic system
for $(\alpha,\beta,\gamma)$,
\begin{equation}
  \begin{pmatrix}
    n_z^2-S & -C & -in_zn_\perp\\
    -C & S-n_z^2-n_\perp^2 & 0\\
    in_zn_\perp & 0 & n_\perp^2-P
  \end{pmatrix}
  \begin{pmatrix}\alpha\\\beta\\\gamma\end{pmatrix}=0 .
  \label{eq:polarization}
\end{equation}
Here $n_\perp=k_\perp/k_0$ and $n_z=k_z/k_0$.
The determinant of this system must vanish, which gives the dispersion
equation for the radial wavenumber,
\begin{equation}
  \begin{aligned}
    &S\,n_\perp^4-\left[(S-n_z^2)(S+P)+C^2\right]n_\perp^2\\
    &\qquad+P\left[(S-n_z^2)^2+C^2\right]=0 .
  \end{aligned}
  \label{eq:dispersion-root}
\end{equation}
Its roots are
\begin{equation}
  \begin{aligned}
    n_\perp^2&=\frac{(S-n_z^2)(S+P)+C^2\pm\sqrt{\Delta}}{2S},\\
    \Delta&=\left[(S-n_z^2)(S+P)+C^2\right]^2\\
    &\qquad-4SP\left[(S-n_z^2)^2+C^2\right].
  \end{aligned}
  \label{eq:dispersion-quadratic}
\end{equation}
At a given frequency, Eq.~\eqref{eq:dispersion-root} is fixed by $S$, $C$,
$P$, and $k_z$, and substituting Eq.~\eqref{eq:stix} gives $n_\perp^2$ at
each frequency. Setting $n_z=0$ checks the signs: the two roots reduce to
$n_\perp^2=P$ and $n_\perp^2=(S^2+C^2)/S$, the ordinary and extraordinary
waves. Without collisions $C$ is purely imaginary, so $C^2=-D^2$ (with
$D=iC$), and the second root is $(S^2-D^2)/S$. In this case $P$ is large and negative, so
one root has $n_\perp^2<0$, while the other has $n_\perp^2>0$ and
describes the fast wave propagating radially, with
$k_\perp=k_0\sqrt{n_\perp^2}$.

Eq.~\eqref{eq:bessel-ansatz} is an exact solution in a uniform plasma
whenever $k_\perp$ is a root of the dispersion equation. Solving
Eq.~\eqref{eq:polarization} gives the ratios between the components, for
example $\beta/\alpha=C/(S-n_z^2-n_\perp^2)$ and
$\gamma/\alpha=-in_zn_\perp/(n_\perp^2-P)$. The transverse components
$E_r$ and $E_\varphi$ share the radial factor $J_1$, and the radial factor
of $E_z$ is $J_0$. Fitting $E_\varphi$ alone therefore determines
$k_\perp$. The azimuthal component satisfies the Bessel equation of order
one
\begin{equation}
  E_\varphi''+\frac1rE_\varphi'
  +\left(k_\perp^2-\frac1{r^2}\right)E_\varphi=0 .
  \label{eq:bessel-eq}
\end{equation}
In the source-free region its two independent solutions are the Hankel
functions $H_1^{(1)}(k_\perp r)$ and $H_1^{(2)}(k_\perp r)$. With the
$\exp(-i\omega t)$ convention, $H_1^{(1)}$ describes an outgoing wave and
$H_1^{(2)}$ an incoming wave. For $k_\perp r\gg1$,
$H_1^{(1)}\propto\exp(ik_\perp r)$ and
$H_1^{(2)}\propto\exp(-ik_\perp r)$. In the source-free region outside the
source and inside the outer absorber ($r_0<r<0.3146$\,m), the field can be
written as
\begin{equation}
  E_\varphi(r)=A\,H_1^{(1)}(k_\perp r)+B\,H_1^{(2)}(k_\perp r),
  \label{eq:hankel-fit}
\end{equation}
where the first term is the wave radiated outward by the antenna and the
second is the wave reflected by the absorber. A root with
$n_\perp^2<0$ in Eq.~\eqref{eq:dispersion-root} gives an imaginary
$k_\perp$ whose cylindrical solution decays exponentially in $r$ and is
negligible inside the measurement window, so Eq.~\eqref{eq:hankel-fit}
keeps only the two terms of the propagating root.

\subsection{Fitting $k_\perp$ from the simulated field}

\begin{figure}[!htb]
  \centering
  \includegraphics[width=\linewidth]{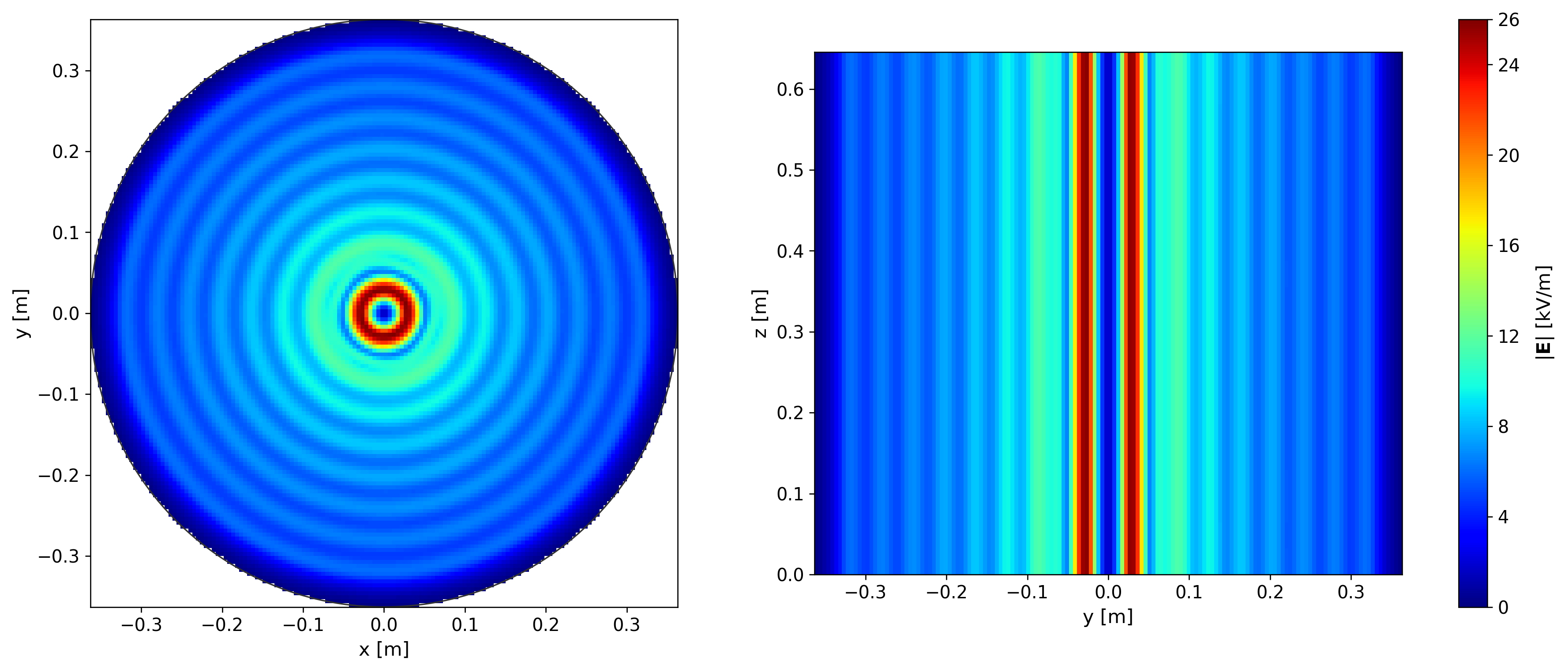}
  \caption{Electric field amplitude $|\bE|$ for the 55\,MHz dispersion
    verification case. The left and right panels show the $xy$ and $yz$
    cross sections. The color scale is in kV/m.}
  \label{fig:dispersion-field-55mhz}
\end{figure}

The fit uses the cell-centered complex vector field written by
PKURF-Cylinder; the azimuthal component on the radial line at
$\varphi=0$ follows from
$E_\varphi=-\sin\varphi\,E_x+\cos\varphi\,E_y$. The source is $m=0$, so the
solution does not depend on the azimuthal angle. We fit the two Hankel
terms of Eq.~\eqref{eq:hankel-fit} over the measurement window
$r\in[0.10,0.30]$\,m. This window lies outside the source
($r_0=0.06$\,m) and inside the outer absorber ($r=0.3146$\,m), and covers
about 1.2--2.9 transverse wavelengths.
Figure~\ref{fig:dispersion-field-55mhz} shows the field amplitude from the
code for the 55\,MHz case. The $xy$ cross section shows the radial wave
structure. The dark center is the zero of $E_\varphi$ on the axis, and the
bright inner ring is the first maximum of the order-one Bessel function, near
$k_\perp r\simeq1.84$. Outside the source the envelope falls as $r^{-1/2}$;
the antenna at $r_0=0.06$\,m sets the source radius, and beyond it the field
is the superposition of the outgoing and reflected Hankel waves. In the $yz$
cross section the amplitude stays nearly constant along $z$.

For a given $k_\perp$, Eq.~\eqref{eq:hankel-fit} is linear in $(A,B)$. With
$E_j$ the field at sample point $r_j$, we first solve the complex
least-squares problem
\begin{equation}
  \min_{A,B}\sum_j\left|E_j-AH_1^{(1)}(k_\perp r_j)
  -BH_1^{(2)}(k_\perp r_j)\right|^2 ,
  \label{eq:hankel-lsq}
\end{equation}
then minimize the relative residual
\begin{equation}
  R(k_\perp)=\frac{\left[\sum_j\left|E_j-AH_1^{(1)}(k_\perp r_j)
  -BH_1^{(2)}(k_\perp r_j)\right|^2\right]^{1/2}}
  {\left[\sum_j|E_j|^2\right]^{1/2}}
  \label{eq:hankel-residual}
\end{equation}
in a one-dimensional scan over $k_\perp$, refined near the minimum with
Brent's method. The fitted value is the $k_\perp$ that minimizes $R$, and
$|B|/|A|$ gives the amplitude reflection ratio in this window.

\subsection{Results and errors}

\begin{figure}[!htb]
  \centering
  \includegraphics[width=\linewidth]{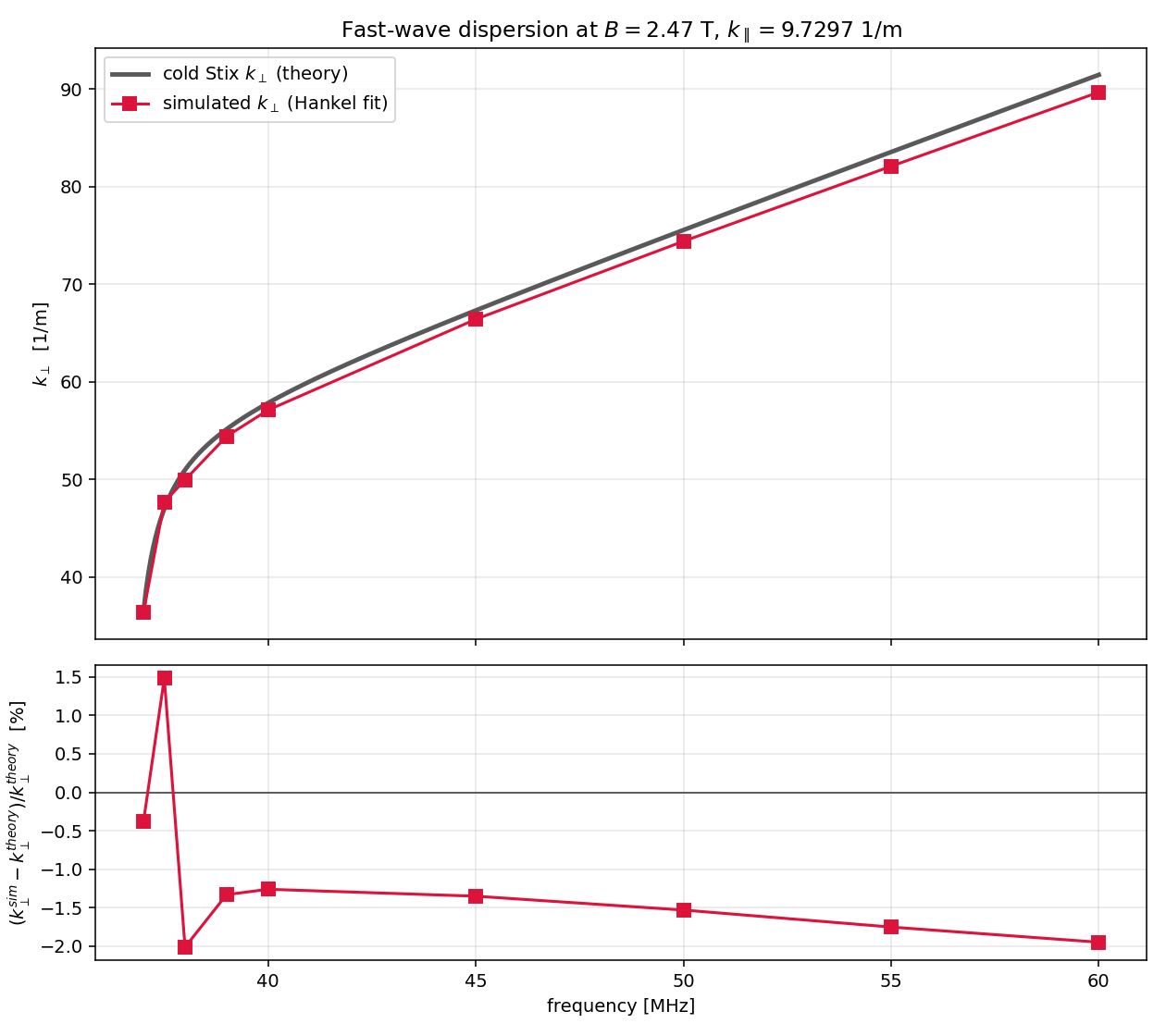}
  \caption{Verification of fast-wave dispersion in the cylinder.
    $B_0=2.47$\,T, $k_z=9.7297$\,m$^{-1}$, and
    $n_e=1.0\times10^{20}$\,m$^{-3}$. The upper panel shows the theoretical
    $k_\perp$ from Eq.~\eqref{eq:dispersion-root} (solid line) and the
    fitted $k_\perp$ (square markers); the lower panel shows the relative
    deviation. The horizontal axis is frequency (MHz), and the vertical
    axes are $k_\perp$ (m$^{-1}$) and relative deviation (\%).}
  \label{fig:dispersion}
\end{figure}

The $k_\perp$ fitted at the nine frequencies falls on the analytical curve
(Fig.~\ref{fig:dispersion}), and the relative deviation
$(k_\perp^{\text{fit}}-k_\perp^{\text{theory}})/k_\perp^{\text{theory}}$
lies between $-2.0\%$ and $+1.5\%$. At 40\,MHz and above the fitted
$k_\perp$ is low, and the deficit grows with frequency, from $-1.26\%$ at
40\,MHz to $-1.95\%$ at 60\,MHz.

Above 40\,MHz the absolute deviation grows with $k_\perp$, which shows that
the error from limited grid resolution grows with the wavenumber. For the second-order scheme used here, the relative
dispersion error grows roughly as $(k_\perp h)^2$, where $h$ is the grid
spacing, and in this case $k_\perp$ rises from $36.5$\,m$^{-1}$ at 37\,MHz
to $91.5$\,m$^{-1}$ at 60\,MHz.

To test this trend we compared two grids: a fine one with
$151\times151\times21$ nodes ($\Delta x=\Delta y=4.84$\,mm,
$\Delta z=32.29$\,mm) and a coarse one with $101\times101\times21$ nodes
($\Delta x=\Delta y=7.26$\,mm, $\Delta z=32.29$\,mm). At 40\,MHz the
absolute deviation grows from $1.26\%$ to $2.97\%$, by a factor of about
2.36; at 80\,MHz it grows by a factor of about 2.24. Both factors are close
to 2.25, the ratio of the squared transverse spacings, so on refinement
this part of the error decreases roughly as the square of the transverse
grid spacing.

\section{Cross-code benchmark with TASK/WF3D}
\label{sec:benchmark}

\subsection{TASK/WF3D}

TASK/WF3D is the three-dimensional full-wave finite-element code of the
TASK suite: it discretizes the vector Helmholtz equation on an unstructured
tetrahedral mesh and solves it as a boundary-value problem, with a
collisional cold-plasma tensor for the plasma response
\cite{Fukuyama2004,Yokoyama2015,Ikezoe2019}. Neither code uses an
azimuthal Fourier mode expansion. The difference lies in the
discretization, where PKURF-Cylinder uses finite differences on a
structured Yee grid (Section~\ref{sec:numerics}) and TASK/WF3D first-order
edge elements on an unstructured mesh. The two methods are similar, which
makes the comparison meaningful.

\subsection{Common physical setup}

All three cases share one geometry: a cavity of radius $R_c=0.34$\,m and
axial length $L=2.0$\,m with a PEC sidewall and PEC endcaps, and a coaxial
plasma column of radius $R_p=0.18$\,m. The axial coordinate is
$z\in[0,2]$\,m in PKURF-Cylinder and $z_{\mathrm{TASK}}=z-1$\,m in
TASK/WF3D, so the midplane of the azimuthal antenna at $z=1.0$\,m
corresponds to $z_{\mathrm{TASK}}=0$.

The static field is a three-dimensional table obtained by truncating the
GAMMA~10/PDX central-cell field to this cavity length; its magnitude
$|\bB|\approx0.40$--$0.42$\,T varies slowly in space. The frequency is
6.18\,MHz and the only ion is H$^+$; its fundamental cyclotron resonance
lies at $|\bB|=0.405$\,T, so the computation includes the resonance
layer.

The electron density has a radial $\cos^2$ profile that peaks on axis,
drops to the background value at $r=R_p$, and is uniform along the whole
cavity. The collision frequency is constant in the bulk
($|z-1|<0.85$\,m); to suppress endcap reflections it is raised artificially
with a $\sin^2$ profile to $\nu/\omega\approx0.5$ over
$0.85<|z-1|<1.0$\,m, which forms absorbing layers at the ends. Both codes
read the same pointwise magnetic field and plasma tables in each case, and
their fields are compared on the same $35\times35\times101$ grid with a
node spacing of 2\,cm.

The three cases use two sets of plasma parameters.
Table~\ref{tab:bench-results} lists the peak electron density and the bulk
$\nu/\omega$; the background density is $1\times10^{15}$\,m$^{-3}$ for the
single loop and $1\times10^{9}$\,m$^{-3}$ for the Nagoya and helical
cases.

\subsection{Antenna geometries}

\begin{figure}[!htb]
  \centering
  \begin{minipage}[b]{0.3\linewidth}
    \centering
    \includegraphics[width=\linewidth]{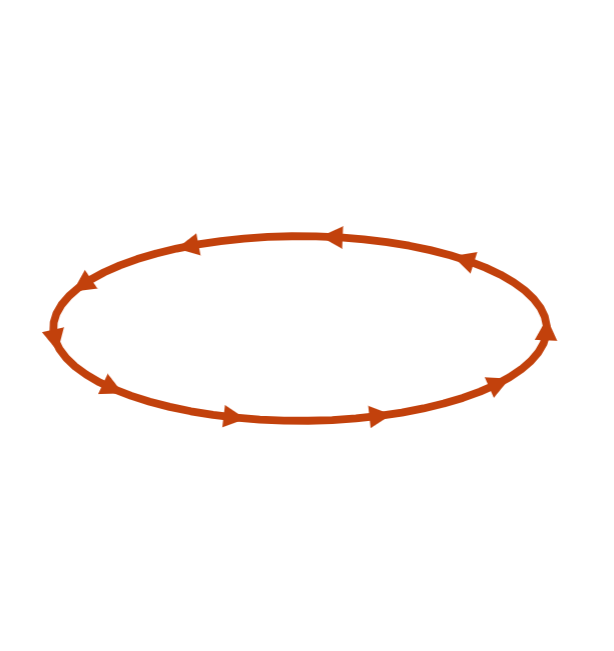}\\[-2pt]
    (a) Single loop
  \end{minipage}\hfill
  \begin{minipage}[b]{0.3\linewidth}
    \centering
    \includegraphics[width=\linewidth]{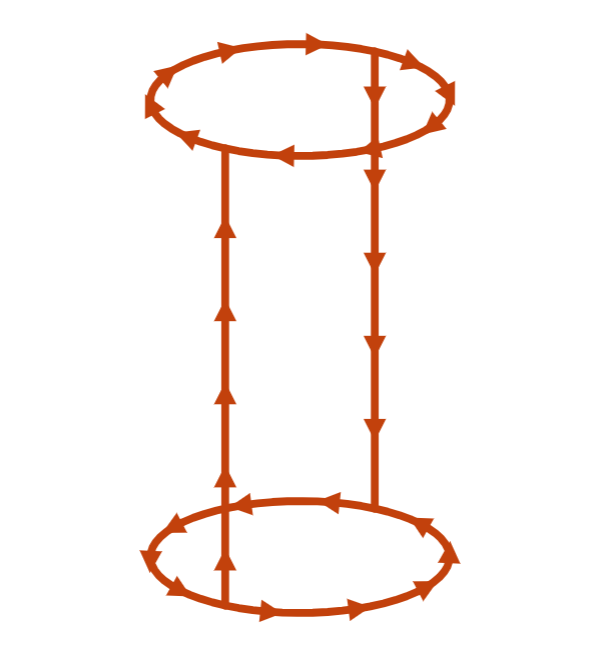}\\[-2pt]
    (b) Nagoya
  \end{minipage}\hfill
  \begin{minipage}[b]{0.3\linewidth}
    \centering
    \includegraphics[width=\linewidth]{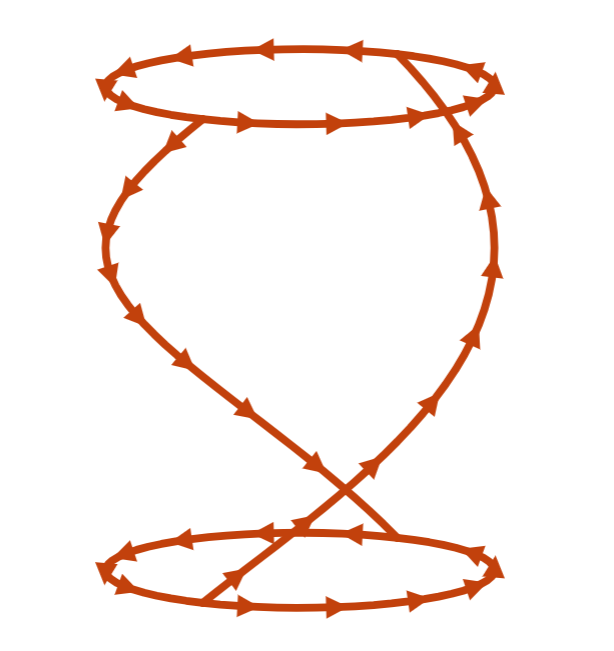}\\[-2pt]
    (c) Helical
  \end{minipage}
  \caption{Current paths of the three antennas.}
  \label{fig:bench-antennas}
\end{figure}

All three antennas are represented by currents along piecewise-linear
paths, and the same geometry is given to both codes. The single loop is an
axisymmetric azimuthal current source; the Nagoya antenna has axial return
branches, and the helical antenna replaces those branches by helical paths
(Fig.~\ref{fig:bench-antennas}).

\subsection{Comparison of absorbed power and field amplitude}

\begin{figure}[!htb]
  \centering
  \includegraphics[width=0.95\textwidth]{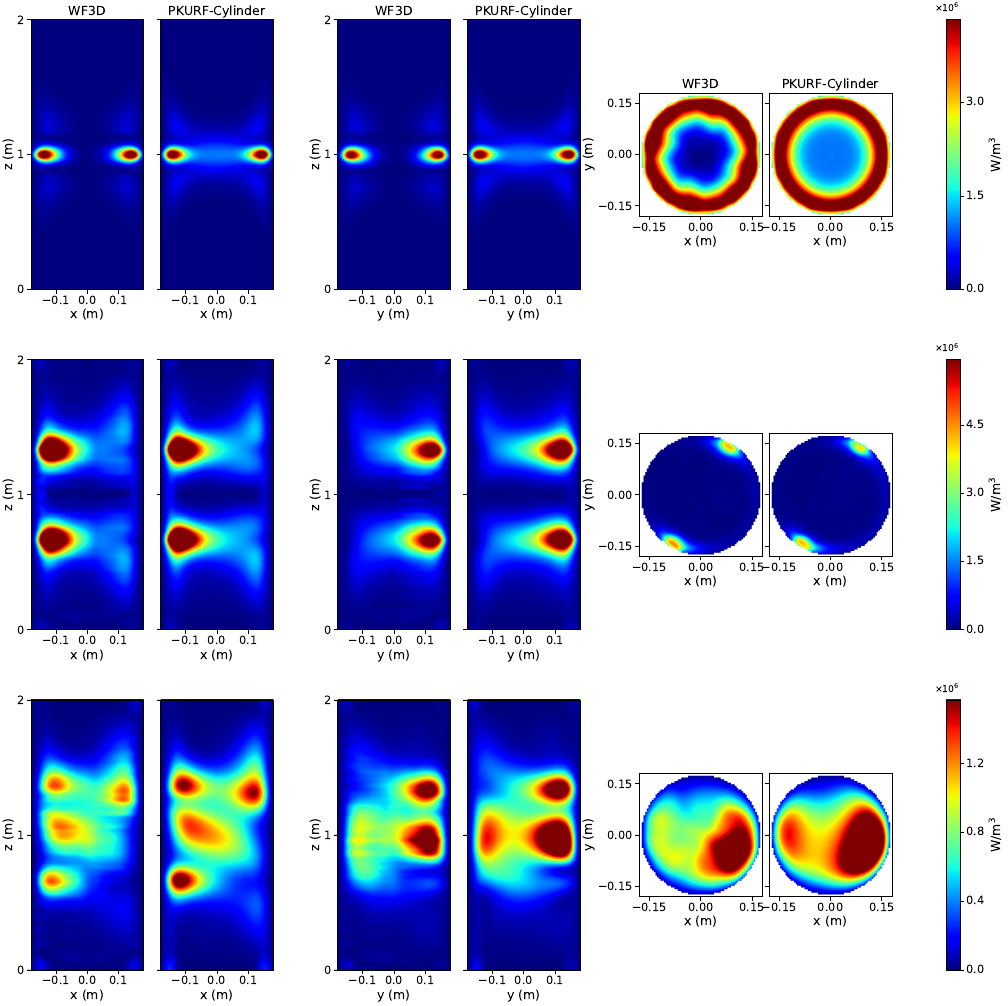}
  \caption{Absorbed power density $p_{\mathrm{abs}}$ for the three
    antennas. The rows show the single-loop, Nagoya, and helical antennas,
    respectively, and the columns the $xz$, $yz$, and $xy$ cross sections.
    In each panel TASK/WF3D is on the left and PKURF-Cylinder on the
    right. The color scale is in W/m$^3$ and is the same within each row.}
  \label{fig:bench-pabs}
\end{figure}

\begin{figure}[!htb]
  \centering
  \includegraphics[width=0.98\textwidth]{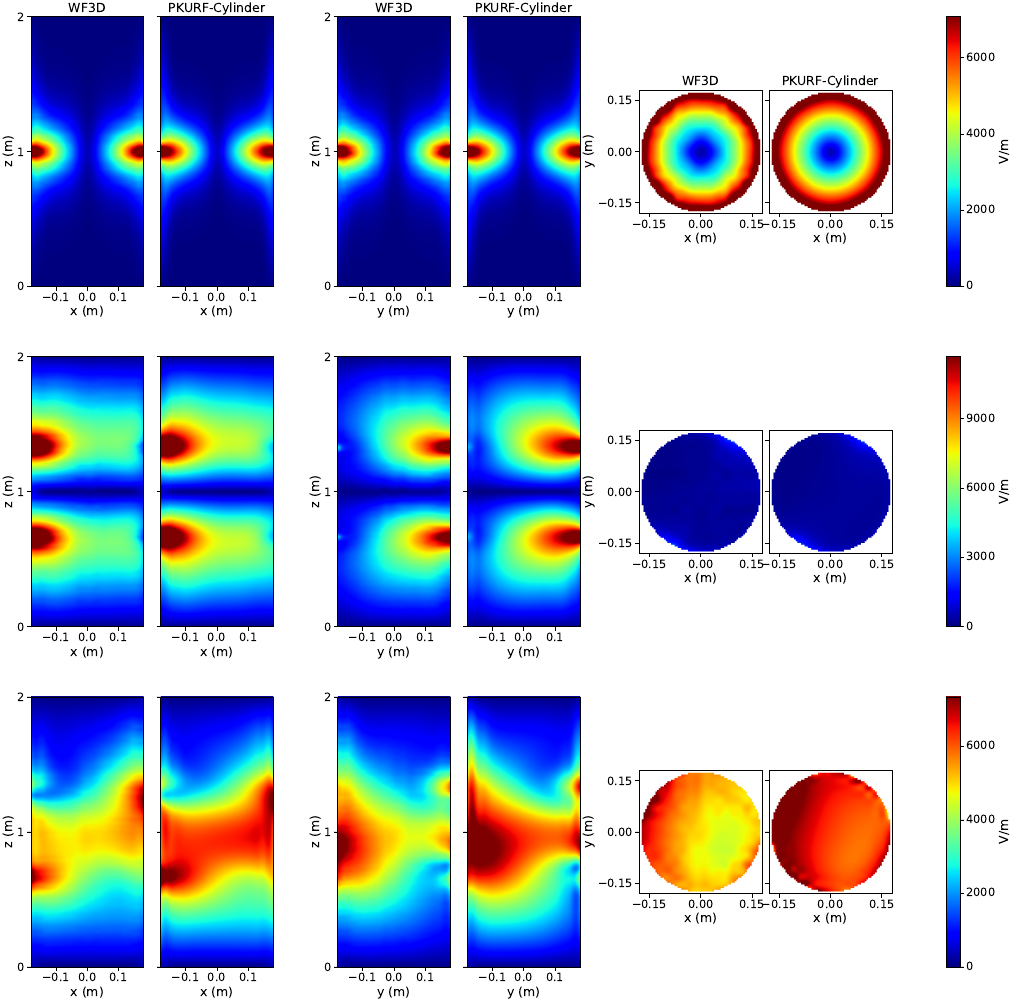}
  \caption{Electric field amplitude $|\bE|$ for the three
    antennas. The rows show the single-loop, Nagoya, and helical antennas,
    respectively, and the columns the $xz$, $yz$, and $xy$ cross sections.
    In each panel TASK/WF3D is on the left and PKURF-Cylinder on the
    right. The color scale is in V/m.}
  \label{fig:bench-E}
\end{figure}

Figures~\ref{fig:bench-pabs} and~\ref{fig:bench-E} compare the absorbed
power densities and field amplitudes from the two codes. The deposition
pattern changes with the antenna, but for a given antenna the two codes
give broadly similar main absorption regions and field distributions; the
field structure of the helical antenna varies in a more complex way.

Table~\ref{tab:bench-results} collects the total absorbed power and the
field correlation coefficients. The relative error in total power is below
$3\%$ for the single loop and Nagoya cases and $11.4\%$ for the helical
case; despite that difference, the pointwise absorbed power correlation
coefficient is about $0.97$ in all three cases. The two codes therefore
give a similar spatial absorption structure.

\begin{table}[!htb]
  \centering
  \caption{Total absorbed power and spatial correlation coefficients for
    the three antenna cases. The total power is the value output by each
    code, and the relative error uses TASK/WF3D as reference. Here WF3D
    and C3D denote TASK/WF3D and PKURF-Cylinder, respectively. The
    coefficients $c_{\mathrm{core}}$, $c_{|\bE|}$, and $c_p$ are the Pearson
    correlation coefficients of (i) the electric field for $r<0.17$\,m,
    (ii) the electric field on the whole sampling grid, and (iii) the
    pointwise absorbed power.}
  \label{tab:bench-results}
  \scriptsize
  \setlength{\tabcolsep}{4pt}
  \begin{tabular}{@{}lccc@{}}
    \toprule
     & Single loop & Nagoya & Helical \\
    \midrule
    $n_e$ [m$^{-3}$] & $3\times10^{18}$ & $1\times10^{18}$ & $1\times10^{18}$ \\
    $\nu/\omega$ & 0.05 & 0.15 & 0.15 \\
    $P_{\mathrm{abs}}^{\mathrm{WF3D}}$ [kW] & 42.0 & 226.2 & 63.1 \\
    $P_{\mathrm{abs}}^{\mathrm{C3D}}$ [kW] & 40.8 & 230.7 & 70.3 \\
    Relative error & $-2.8\%$ & $+2.0\%$ & $+11.4\%$ \\
    $c_{\mathrm{core}}$ & 0.998 & 0.996 & 0.990 \\
    $c_{|\bE|}$ & 0.993 & 0.980 & 0.970 \\
    $c_p$ & 0.969 & 0.970 & 0.971 \\
    \bottomrule
  \end{tabular}
\end{table}

TASK/WF3D outputs only the total absorbed power, not a pointwise
$p_{\mathrm{abs}}$, so we rebuild the absorbed power distribution from its
electric field output with Eq.~\eqref{eq:power} and use the result to
compute $c_p$. The rebuilt total power is $6$--$18\%$ lower than the value
reported by TASK/WF3D, because point sampling and finite-element quadrature
weight the power differently; the table therefore lists the total power
reported by each code and the correlations computed from the rebuilt
distribution.

\section{Summary and outlook}
\label{sec:summary}

We presented PKURF-Cylinder, a three-dimensional frequency-domain code
that uses finite differences throughout, for simulating the propagation and
absorption of ion cyclotron resonance heating (ICRH) waves in a magnetized
plasma in a linear device. For a uniform plasma in a straight cylinder, the
numerical results agree with the analytical dispersion relation, and for
three ICRH antenna cases on GAMMA~10/PDX, PKURF-Cylinder and TASK/WF3D
give consistent electric field and power absorption distributions. These
results show that PKURF-Cylinder can simulate the three-dimensional ICRH
wave field and the power absorption in a linear device under the conditions
tested here.

Finite differences give relatively high accuracy and efficiency, and also
suit hot-plasma simulation (\todo{Add a reference on finite-difference
simulations of hot plasmas.}); we have already implemented a finite-difference solution that
uses the hot-plasma dielectric tensor of the tokamak core and will extend
PKURF-Cylinder in that direction. For complex device geometry, we have
completed two-dimensional coupled simulations, with finite differences in
the tokamak core plasma and finite elements outside the plasma edge
(\todo{Add a reference on the two-dimensional coupled simulations.}). The
next step is a three-dimensional algorithm that couples a finite-difference
core with a finite-element edge region; on that basis we will extend
PKURF-Cylinder to tokamak and stellarator configurations, to support the
analysis of their ICRH schemes.

\section*{Acknowledgments}
The authors thank Hua Zhou, Zhibin Guo, Zeyu Cai, Jingyi Yu, Ge Wang, and
Sizhe Duan for helpful discussions. This work was supported by the National MCF Energy
R\&D Program of China (Grant No.~2025YFE03000100).

\section*{Declaration of competing interest}
The authors declare that they have no known competing financial interests
or personal relationships that could have appeared to influence the work
reported in this paper.

\section*{Data availability}
The PKURF-Cylinder source code had not been released publicly at the time
of writing.
The benchmark configuration files, the map data behind
Figs.~\ref{fig:bench-pabs} and~\ref{fig:bench-E}, and the postprocessing and
plotting scripts are available from the corresponding author upon reasonable
request.

\section*{Declaration of generative AI and AI-assisted technologies in the manuscript preparation process}
During the preparation of this work, the authors used generative AI tools to
help write the plotting and postprocessing scripts that produce
Figs.~\ref{fig:bench-pabs} and~\ref{fig:bench-E} from archived solver output.
The manuscript text was written, revised, and reviewed by the authors
themselves. After using the tools, the authors reviewed and edited the content
as needed and take full responsibility for the content of the published
article.

\appendix
\section{Governing equations of TASK/WF3D}
\label{app:wf3d-equations}

TASK/WF3D solves for the linear radio-frequency electric field response in
the frequency domain, for a prescribed static magnetic field, species
densities, and collision frequencies. With the $\exp(-i\omega t)$
convention, Maxwell's equations and the constitutive relations are
\begin{equation}
  \begin{aligned}
    \nabla\times\bE&=i\omega\bB_1,
    &\nabla\times\bH_1&=\bJ_a-i\omega\bD,\\
    \bB_1&=\mu_0\bH_1,
    &\bD&=\varepsilon_0\boldsymbol\varepsilon_r\bE.
  \end{aligned}
  \label{eq:app-wf3d-maxwell}
\end{equation}
Here $\bJ_a$ is the prescribed antenna current density, and the relative
dielectric tensor $\boldsymbol\varepsilon_r$ describes the plasma response.
With the relative plasma permeability set to $\mu_r=1$, eliminating the
radio-frequency magnetic field gives the governing equation for the
electric field,
\begin{equation}
  \nabla\times\nabla\times\bE-k_0^2\boldsymbol\varepsilon_r\bE
  =i\omega\mu_0\bJ_a,\qquad k_0=\frac{\omega}{c}.
  \label{eq:app-wf3d-wave}
\end{equation}

For each species $s$, the local linear cold-fluid response satisfies
\begin{equation}
  m_s(\nu_s-i\omega)\mathbf v_s
  =q_s\bigl(\bE+\mathbf v_s\times\bB_0\bigr),\qquad
  \bJ_s=n_sq_s\mathbf v_s,
  \label{eq:app-wf3d-fluid}
\end{equation}
where $q_s$, $m_s$, $n_s$, and $\nu_s$ are the charge, mass, number
density, and collision frequency of the species. Define the squared plasma
frequency and the signed cyclotron angular frequency as
\begin{equation}
  \omega_{ps}^2=\frac{n_sq_s^2}{\varepsilon_0m_s},\qquad
  \Omega_s=\frac{q_sB_0}{m_s},\qquad
  \mathbf b=\frac{\bB_0}{B_0}.
  \label{eq:app-wf3d-frequencies}
\end{equation}
In local coordinates with the axis along $\mathbf b$, let
\begin{equation}
  \begin{aligned}
    T_s&=\frac{\omega_{ps}^2(\omega+i\nu_s)}
    {\omega[(\omega+i\nu_s)^2-\Omega_s^2]},\\
    G_s&=\frac{\omega_{ps}^2\Omega_s}
    {\omega[(\omega+i\nu_s)^2-\Omega_s^2]},\\
    L_s&=\frac{\omega_{ps}^2}{\omega(\omega+i\nu_s)}.
  \end{aligned}
  \label{eq:app-wf3d-scalars}
\end{equation}
Then $S=1-\sum_sT_s$, $D=\sum_sG_s$, and $P=1-\sum_sL_s$, and the relative
dielectric tensor reads
\begin{equation}
  \boldsymbol\varepsilon_r
  =S(\unit-\mathbf b\mathbf b^{\mathsf T})+P\mathbf b\mathbf b^{\mathsf T}
  +iD[\mathbf b]_\times,
  \qquad [\mathbf b]_\times\mathbf v=\mathbf b\times\mathbf v.
  \label{eq:app-wf3d-dielectric}
\end{equation}


\end{document}